\documentclass[aps,prb,twocolumn,superscriptaddress,floatfix,amsmath,amssymb]{revtex4-2}
\usepackage{multirow}
\usepackage{graphicx}
\usepackage{bm}
\usepackage{dcolumn}
\usepackage{picture}
\usepackage[colorlinks=true,linkcolor=blue,urlcolor=blue,citecolor=blue]{hyperref}
\usepackage{natbib}
\usepackage{amsmath}
\usepackage{times}
\usepackage{float}
\usepackage{color}
\usepackage{xcolor}
\usepackage{soul}
\usepackage{amssymb}
\usepackage{booktabs}
\usepackage{adjustbox}
\usepackage{threeparttable}
\begin{document}

\newcommand{\PMIO}{Pr$_2$MgIrO$_6$}
\newcommand{\PSMIO}{PrSrMgIrO$_6$}
\title{Signature of coexistent fast and slow spin dynamics in a mixed 4$f$/5$d$ iridate double perovskite PrSrMgIrO$_6$}

\author{Abhisek Bandyopadhyay}
\altaffiliation{These authors contributed equally to this work}
\affiliation{ISIS Neutron and Muon Source, STFC, Rutherford Appleton Laboratory, Chilton, Didcot, Oxon OX11 0QX, United Kingdom}
\affiliation{Department of Physics, R. B. College (A Constituent Unit of L N Mithila University, Darbhanga), Dalsinghsarai, Samastipur-848114, Bihar, India}

\author{Debu Das}
\altaffiliation{These authors contributed equally to this work}
\affiliation{School of Materials Science, Indian Association for the Cultivation of Science, Jadavpur, Kolkata-700032, India}
\author{Dheeraj Kr. Pandey}
\affiliation{Department of Physics, R. B. College (A Constituent Unit of L N Mithila University, Darbhanga), Dalsinghsarai, Samastipur-848114, Bihar, India}

\author{A. Puri}
\affiliation{Department of Physics and Astronomy, Alma Mater Studiorum-Universita di Bologna, Viale Berti Pichat 6/2, 40127 Bologna, Italy}
\affiliation{CNR - Istituto Officina dei Materiali, Grenoble c/o ESRF, The European Synchrotron, 71 Avenue des Martyrs, 40220-38043 Grenoble Cedex 9, France}

\author{S. Uthayakumar}
\affiliation{ISIS Neutron and Muon Source, STFC, Rutherford Appleton Laboratory, Chilton, Didcot, Oxon OX11 0QX, United Kingdom}
\affiliation{Department of Physics, Royal Holloway University of London, Egham, TW20 0EX, United Kingdom}
\author{G. B. G. Stenning}
\affiliation{ISIS Neutron and Muon Source, STFC, Rutherford Appleton Laboratory, Chilton, Didcot, Oxon OX11 0QX, United Kingdom}



\author{M. Telling}
\affiliation{ISIS Neutron and Muon Source, STFC, Rutherford Appleton Laboratory, Chilton, Didcot, Oxon OX11 0QX, United Kingdom}

\author{D. T. Adroja}
\affiliation{ISIS Neutron and Muon Source, STFC, Rutherford Appleton Laboratory, Chilton, Didcot, Oxon OX11 0QX, United Kingdom}
\affiliation{Highly Correlated Matter Research Group, Physics Department, University of Johannesburg, Auckland Park 2006, South Africa}

\author{Sugata Ray}
\affiliation{School of Materials Science, Indian Association for the Cultivation of Science, Jadavpur, Kolkata-700032, India}

\date{\today}

\begin{abstract}
We, in this work, experimentally investigate the low-temperature magnetism of a non-Kramers Pr-based double perovskite iridate \PSMIO using a combined DC, AC magnetic susceptibility (down to 50 mK), specific heat (down to 100 mK), and muon-spin-rotation/relaxation ($\mu$SR down to 50 mK) study. Our structural, chemical, and electronic characterizations reveal a pure single phase sample without any detectable site-disorder and stoichiometric deviation, along with the desired Pr$^{3+}$ and Ir$^{5+}$ valence states. Despite dominant antiferromagnetic exchange interaction, the detailed DC \& AC magnetic susceptibility, specific heat, and $\mu$SR measurements refute any kind of static magnetic ordering in this system down to at least 0.05 K. Further, our in-depth ZF and LF-$\mu$SR data analyses evidence the persistence of strong quantum spin fluctuations down to the lowest measured 0.05 K. 
The effect of geometrical exchange frustration from the equilateral Ir-triangular network brings enhanced quantum fluctuations, which together with magnetic dilution of the Pr-sublattice upon Sr-substitution,  prevent \PSMIO~from magnetic ordering and favor settling a spin-liquid-like dynamic magnetic ground state. 
Lastly, our low-$T$ magnetic specific heat data display a combined linear and quadratic temperature-dependence, indicating gapless spinon excitations, and possible Dirac QSL ansatz with linear spinon dispersion, respectively.~ 

\begin{description}
\item[Keyword]
Spin orbit coupling (SOC), 5$d$ iridate, Magnetic frustration, Quantum spin liquid (QSL), DC \& AC Magnetizations, Specific heat, Muon-spin-relaxation.
\end{description}
\end{abstract}

\maketitle

{\it Introduction:} Over the last few decades, geometrical frustrated quantum magnets have turned out to be one of the most pioneering research areas among the condensed matter and materials physicists due to a plethora of possibilities in terms of the unconventional magnetic ground states with non-trivial topological spin-excitations \cite{Balents_nature_2010,Sachdev_natphys_2008,Harris_PRL_1997,Khatua_communphys_2022,Balz_natphys_2016}. For example, Quantum spin liquid (QSL) is an exotic phase of matter where the electron spins continue to fluctuate till down to the lowest temperature ($T \rightarrow 0$) without spontaneous symmetry breaking. Such a QSL phase denies conventional magnetic ordering, and maintains a strongly quantum-entangled overall dynamic liquid-like magnetic ground state \cite{Balents_nature_2010,Savary_2017,Broholm_Science_2020,Wen_QSL_2019,Niggemann_JPCM_2020}. Remarkably further, the QSL materials can host the emergent low-energy fractionalized quasiparticle excitations (e.g. Majorana fermions, chargeless spinons, Gauge flux) \cite{Balents_nature_2010,Savary_2017,Broholm_Science_2020,Wen_QSL_2019,Niggemann_JPCM_2020}, and are important from the perspective of both fundamentals (e.g. understanding high temperature superconductivity) and technological applications (e.g. future generation topological quantum computation) \cite{Savary_2017,Balents_nature_2010,Anderson_1987,Baskaran_1987}.   
\par
In this context, the higher $d$ transition metal oxides (TMOs), in particular 5$d$ iridates have been serving as a fertile materials platform due to the intricate interplay of several competing energy scales such as spin-orbit coupling (SOC), electron correlation, crystal field energy, Hund's coupling, noncubic crystal distortion, hopping, orbital hybridization, covalent interaction, bandwidth, and magnetic exchange interactions, leading to a diverse spectrum of novel quantum ground states including the QSL phase  \cite{Hermanns_review_2018,Chun_natphys_2015,Takayama_JPSJ_2021,Li_natcommun_2021,TKD_PRB_2017,Kumar_PRB_2016,Nag_prl_2016,Nag_prb_2018,Nag_prb1_2018,Own_prb_2022}. On top of it, the pertinent multiple Ir-valence states (3+, 4+, 5+, 6+) and the resulting varying Ir-$d$ electron occupancy in real solids brings inevitable changes in the ground state magnetic and electronic properties \cite{Bhowal_JMMM_2020}, making the iridium oxide systems even more appealing in regards to the intriguing quantum magnetism study. The strong spin-orbit entanglement of the 4$d$/5$d$ valence electrons of the TM ion favors formation of quantum singlets, thus softening conventional magnetic order through enhanced quantum fluctuations among the magnetic moments and expediting a liquid-like dynamic ground state without spontaneous symmetry breaking. On this line, the 5$d^4$ iridates with spontaneously generated suppressed finite local moments provide an effective pathway to investigate the QSL physics and related phenomena \cite{Nag_prl_2016,Nag_prb_2018,Nag_prb1_2018,Own_prb_2022,Own_jpcm_2024,Khan_PRB_2019}. 
\par
In such a backdrop, we recently studied two members $x$ = 0 and 0.5 of the non-Kramers Pr$^{3+}$-based iridate double perovskite Pr$_{2-x}$Sr$_x$MgIrO$_6$ series and established long-range antiferromagnetic ordering of both the Pr- and Ir-sublattices below $\sim 14.5$ and $\sim 7.5$~K, respectively, within the same propagation vector $k = (\frac{1}{2},0,\frac{1}{2})$ \cite{own_arXiv2026}. In the present work, we prepared pure single-phase powders of the $x$ = 1 member, PrSrMgIrO$_6$ (abbreviated as PSMIO from now onward), of the titled series and investigated the magnetic ground state using a detailed study of DC \& AC magnetic susceptibility (down to 0.05 K), specific heat (down to 0.125 K), and local-probe muon-spin-relaxation ($\mu$SR, down to 0.05 K) measurements. All these experimental results point to the existence of dynamically correlated Pr- and Ir-local moments down to at least 0.05 K, and emergence of a dynamic spin-fluctuating liquid-like magnetic ground state of \PSMIO~along with the gapless low-lying spinon excitations.  
\par
{\it Results and Discussion:} Polycrystalline \PSMIO was prepared following the same procedure [see Sec. I of Supplementary Material (SM)] as stated in Ref. \cite{Own_prb_2019}. First, the Rietveld refined room-temperature x-ray powder diffraction (XRPD) pattern of PSMIO [Fig. S1(a) in SM] reveals pure single-phase of monoclinic $P2_1/n$ crystal symmetry without any detectable Mg/Ir antisite disorder. The results from 300 K structural refinement are listed in Table SI of SM. Structural analysis further refers strong trigonal distortion of the IrO$_6$ octahedra and formation of nearly equilateral Ir-triangular network with slightly differed two-types of Ir-Ir bond lengths (see details in SM), thus exposing the system to high extent of geometrical frustration. The scanning electron microscopy-energy dispersive x-ray (SEM-EDX) results further confirm the chemical homogeneity of this sample and that the actual cation-stoichiometry is retained at the desired composition {\it i.e.}, Pr:Sr:Mg:Ir = 1.00(2):1:0.98(9):0.99(8) $\approx$ 1:1:1:1, to within the given accuracy of the measurement. On top of it, the x-ray photoemission spectroscopy (XPS) measurements at the Ir-4$f$ and Pr-3$d_{5/2}$ core-levels (see Fig. S2 (a) and (b) in SM) verify the 5+ and 3+ valence states, respectively, of Ir and Pr in this sample, consistent with the stoichiometric formula. Furthermore, these cation valence states have been corroborated from the bond valence sum (BVS) calculations at each of the Ir \& Pr-sites, giving rise to a rough estimate of Ir-valence to be 4.99(6) and Pr-valence to be 3.02(5). 

Following the structural, chemical, and electronic characterizations, 
the Ir-$L_2$ \& $L_3$ edge x-ray absorption near edge structure (XANES) spectra were measured and the corresponding {\it white lines} were analyzed (see details in the SM) in order to gain a quantitative understanding of the effective SOC of Ir-5$d$ in PSMIO. As presented in Fig. S3, our results yield a branching ratio (BR) of $\sim~3.5$ 
and the expectation value of the spin-orbit operator, $\bf{<L.S>}$ to be $\sim2.1(\hbar^2)$. Clearly, these values are larger than the statistical BR (= 2.0) case with negligible SOC, but noticeably smaller than those of the strongly spin-orbit coupled Ir-oxide systems \cite{Laguna_BR_PRL_2010,Clancy_BR_PRB_2012,Kenney_PRB_2019,Aczel_PRB_2019,Zoghlin_BR_JPCM_2021}. Such a reduced value of BR and the $\bf{<L.S>}$ inevitably refer to the fact that the effective SOC strength of Ir in PSMIO is at most moderate, and certainly far below the atomic strong SOC-derived $jj$ coupling limit. 
Taken together the Ir-$L_3$ edge RIXS study in ref. \cite{Own_prb_2019}, this BR analysis suggests that the atomic-like strong SOC-assisted pure $J_{eff} = 0$ nonmagnetic picture would not be an appropriate description for iridium in our PSMIO system. Rather, such a departure from the ideal $J_{eff} = 0$ model in our present study is consistent with the reported other 5$d^4$ Ir-oxide systems in the context of spontaneous finite Ir$^{5+}$ magnetism \cite{Own_prb_2022,Own_jpcm_2024,Nag_prl_2016,Nag_prb_2018,Nag_prb1_2018}, as also highlighted in the magnetic discussion part later in this paper.        
\par
\begin{figure}
\centering
\includegraphics[width=0.5\textwidth]{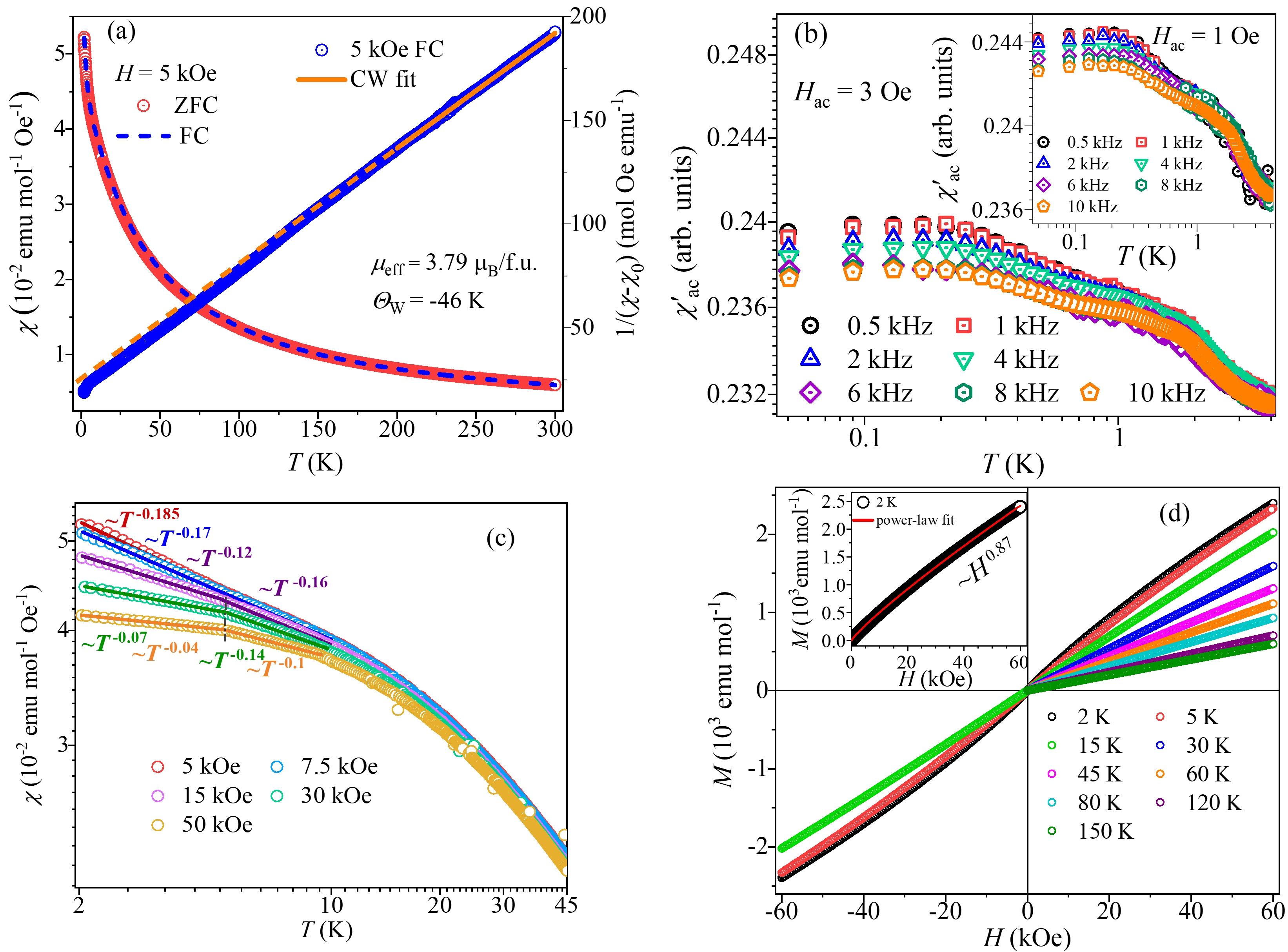}
\caption{(a) 5 kOe ZFC and FC DC susceptibility data (Left Y-axis) along with Curie-Weiss fitting in the 200 to 300~K range (Right Y-axis). (b) Temperature dependence of real part of the AC magnetic susceptibility $\chi^{\prime}(T)$ under 3 Oe (main panel) and 1 Oe (inset) excitation fields; (c) Low-temperature power-law behaviors of the $\chi(T)$ data. (d) $M~vs.H$ isotherms at some selected temperatures, Inset: power-law variation of the 2~K $M-H$ curve.}
\label{FIG:MT}
\end{figure}
Next, the temperature-dependence of both zero-field-cooled (ZFC) and field-cooled (FC) bulk DC susceptibility measurements were carried out under various applied magnetic fields ranging from 5 kOe to 50 kOe, the results of which are presented in Fig. \ref{FIG:MT} (a) and Fig. S4 of SM. No anomaly and ZFC/FC splitting are observed throughout the measured $T$-range, precluding magnetic phase transition or spin-freezing. Now, considering uncertainties in the Curie-Weiss (CW) fitting parameters of the disordered magnetic materials \cite{Nag_JMMM} depending on the choice of applied magnetic field field and the $T$-range of CW analysis, the 5 kOe field-cooled $\chi-T$ curve was fitted between 200 and 300 K using the CW law [Fig. \ref{FIG:MT}(a)], $\chi = \chi_0~+~\frac{C}{(T-\Theta_W)}$, where $\chi_0$, $C$, and $\Theta_W$, are, respectively, temperature-independent susceptibility contribution, Curie constant, and Weiss temperature. This fitting yields an effective magnetic moment, $\mu_{eff} \sim$ 3.8 $\mu_B/f.u.$, and a $\Theta_W$ value of $\approx$~-45 K, indicating strong antiferromagnetic exchange. Below $\sim$200 K, the $\chi(T)$ data deviates from CW behavior, mostly due to Pr$^{3+}$ crystal-electric-field (CEF) effect \cite{Bu_prb_2022}. 
The $T$-dependence of real part of the AC magnetic susceptibility data $\chi^{\prime}(T)$ [Fig. \ref{FIG:MT} (b) and Fig. S4 (c) of SM], recorded between 0.05 and 4 K as well as 2 and 150 K at different frequencies, reveal neither a peak/cusp-like feature nor any notable frequency dispersion down to 0.05 K, refuting magnetic long-range ordering or spin-frozen ground state. Moreover, the $\chi^{\prime}$ tends to nearly saturate below $\sim$0.5 K with a large value, reflecting evidence of spin-fluctuations down to 0.05 K and substantial low-energy excitations in \PSMIO. This is supported further by the nearly temperature-independent low-$T$ ($< 5$~K) DC susceptibility in highest applied 50 kOe field [Fig. \ref{FIG:MT}(c)]. The sufficiently strong AFM exchange together with the absence of spin-ordering/freezing down to 0.05 K refer to the strong magnetic frustration (frustration index, $f = \frac{\Theta_W}{T_{min}} \approx$~900 $>>$ 1), and hence, promising QSL candidacy in this system. Further, instead of a Curie-tail ($\chi~\propto~T^{-1}$), the low-temperature ($<10$ K) $\chi(T)$ data follows a power-law dependence, $\chi \sim T^{-\alpha_s}$, with two distinct regions [see in Fig. 1(c) and discussion in SM]. In addition, at $T <$ 5.5 K, the field-dependence becomes much stronger with more pronounced sub-Curie behavior in terms of gradually decreasing exponent $\alpha_s$. Such a progressively regressed low-temperature bulk DC susceptibility with increasing field is consistent with the presence of intrinsic finite spin-degrees of freedom and low-energy spin excitations, as reported in case of fluctuating local moments rather than the static magnetic order \cite{okamoto_PRL_2007,Greedan_JMC_2001,Choi_prl_2019}. The $M-H$ isotherms [Fig. \ref{FIG:MT} (d)] don't show any sign of hysteresis (neither coercivity nor remanent magnetization) even at 2 K, which, together with negative interception onto the $M^2$-axis of the 2 \& 5 K Arrott plots [see Fig.S4 (b) of SM], is in agreement with the absence of spontaneous magnetization vis-\`{a}-vis ferromagnetic components in PSMIO. Notably further, the 2 K $M-H$ data follows a power-law dependence, $M \sim H^{1-\alpha_m}$ [inset to Fig. \ref{FIG:MT} (d)] with $\alpha_m =$ 0.13, over the paramagnetic Brillouin function-like behavior. The similarity in the low-temperature power-law behaviors of $\chi(T)$ and $M(H)$ argues against extrinsic paramagnetic impurities to be at the origin of the low-$T$ magnetic response in this system. Instead, these results convey the characteristic feature of frustrated quantum magnetic ground state with abundant low-energy spin excitations, as commonly discussed for systems hosting either QSL or random-singlet, or valence-bond-like ground states \cite{Choi_prl_2019,Kimchi_natcom_2018,Lee_prb_2023,Own_prb_2024}.
\par
\begin{figure}
\centering
\includegraphics[width=0.5\textwidth]{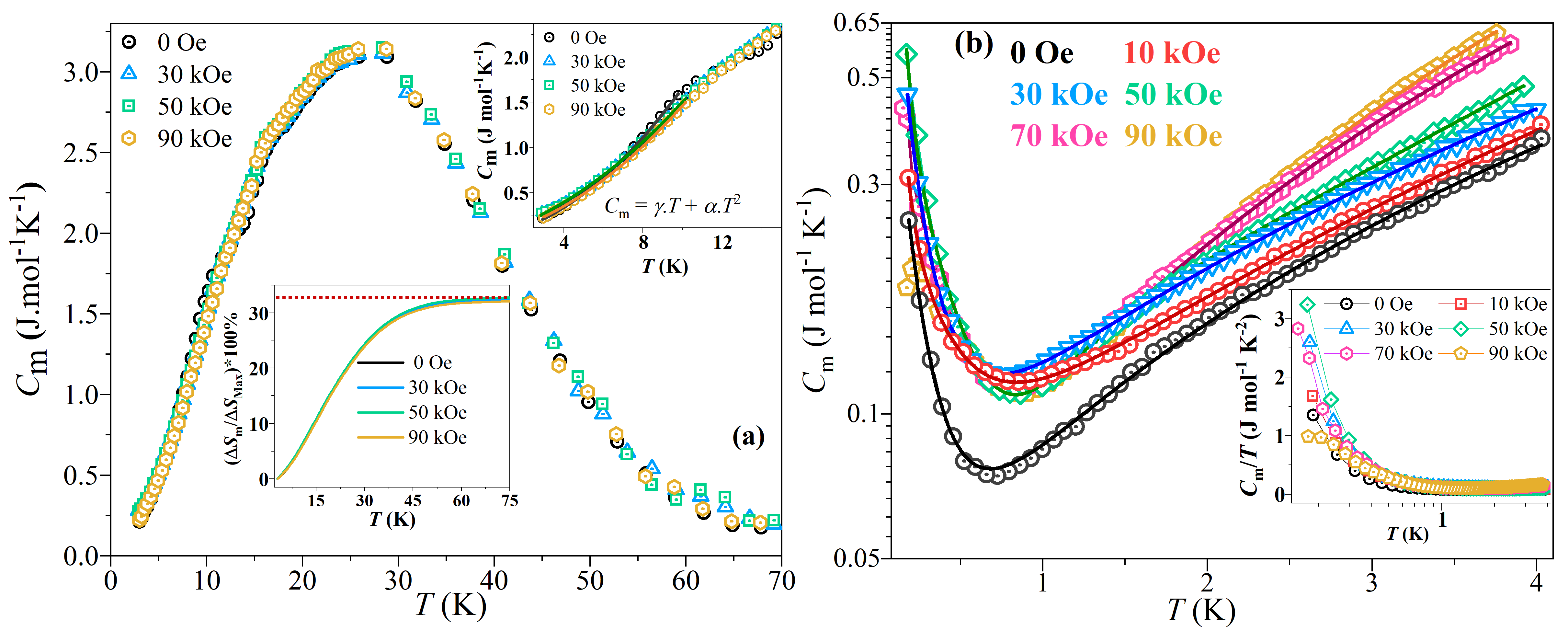}
\caption{(a) Magnetic contribution of the specific heat by subtracting lattice contribution using Debye-Einstein formula; Right corner inset of (a) presents the fitting on magnetic contribution up to 10 K and middle inset represent released entropy at different magnetic fields. (b) Magnetic specific heat capacity in the mK regime with fitting. The inset of (b) shows $\frac{c_m}{T}$ Vs T in mK region.}
\label{FIG:HC}
\end{figure}
We now discuss the magnetic specific heat ($C_m$) data [in the $T$-window of both 0.15-4 K and 2-70 K, shown in Fig. \ref{FIG:HC} (a) and (b)], which provide insight into the magnetic ground state and the nature of low-energy spin excitations in PSMIO. Absence of any sharp peak or anomaly down to 0.125 K further rejects a magnetic transition. After excluding the phonon contribution from the total 2-260 K $C_p(T)$ data (see detail discussion in SM), the $C_m(T)$ data show a broad, strictly field-independent maximum centered around 25 K [Fig. \ref{FIG:HC} (a)], indicating frustrated nature of magnetic exchange interactions, rather than paramagnetic impurity-driven two-level Schottky effect \cite{Own_prb_2024,Own_prb_2022,Cheng_prl2011,Srimanta_prb2021}. Following the broad feature, all the $C_m-T$ data, in the 2 to 10 K region, exhibit a linear plus quadratic $T$-dependence [see top right inset of Fig. \ref{FIG:HC}(a)], giving rise to finite $T$-linear contribution, suggesting the presence of gapless spin-excitations from a metal-like spinon fermi surface, as reported in several QSL candidates \cite{Own_prb_2024,Nag_prl_2016,Srimanta_prb2021,Norman_prl2009,Shen_nature2016,Ortiz_nature2023,Nag_prb_2018}. The release of magnetic entropy is only $\sim 32.6\%$ of the maximum (see lower inset of Fig. \ref{FIG:HC}(a) and discussion in SM), corroborating persistent spin-fluctuations and low-energy spin-excitations
\cite{Own_prb_2024,Own_prb_2022,Mustonen_naturecommun2018,Kitagawa_nature2018}. In addition, the 0.125-4 K $C_m-T$ data were analyzed using the relation, $C_m$ = $\gamma~T~+~\alpha~T^2~+~\delta~T^{-2}~+~D~T~(-log~T)$ [see Fig. \ref{FIG:HC}(b) and Fig. S5 (a)-(d), and discussion in SM]. 
The negative logarithmic temperature-dependence of $C_m/T$ with merely field-dependent coefficient indicate the emergence of quantum criticality in this material \cite{Own_jpcm_2024,Rajesh_qcsl_prb2022}. The linear $T$-dependence of $C_m$ together with finite $T$-linear term 
implies low-lying gapless spinon excitations, and is typical of the reported many gapless QSL materials \cite{Own_prb_2024,Nag_prl_2016,Norman_prl2009,Shen_nature2016,Ortiz_nature2023}. On top of it, the $T^2-$dependence of magnetic origin may be the consequence of gapless low-energy Dirac spinon excitations with a linear dispersion, as discussed in the context of Dirac QSL systems \cite{Hu_prl2019,Kundu_prl2020,Bag_prl2024}.
\par
\begin{figure}
\centering
\includegraphics[width=0.5\textwidth]{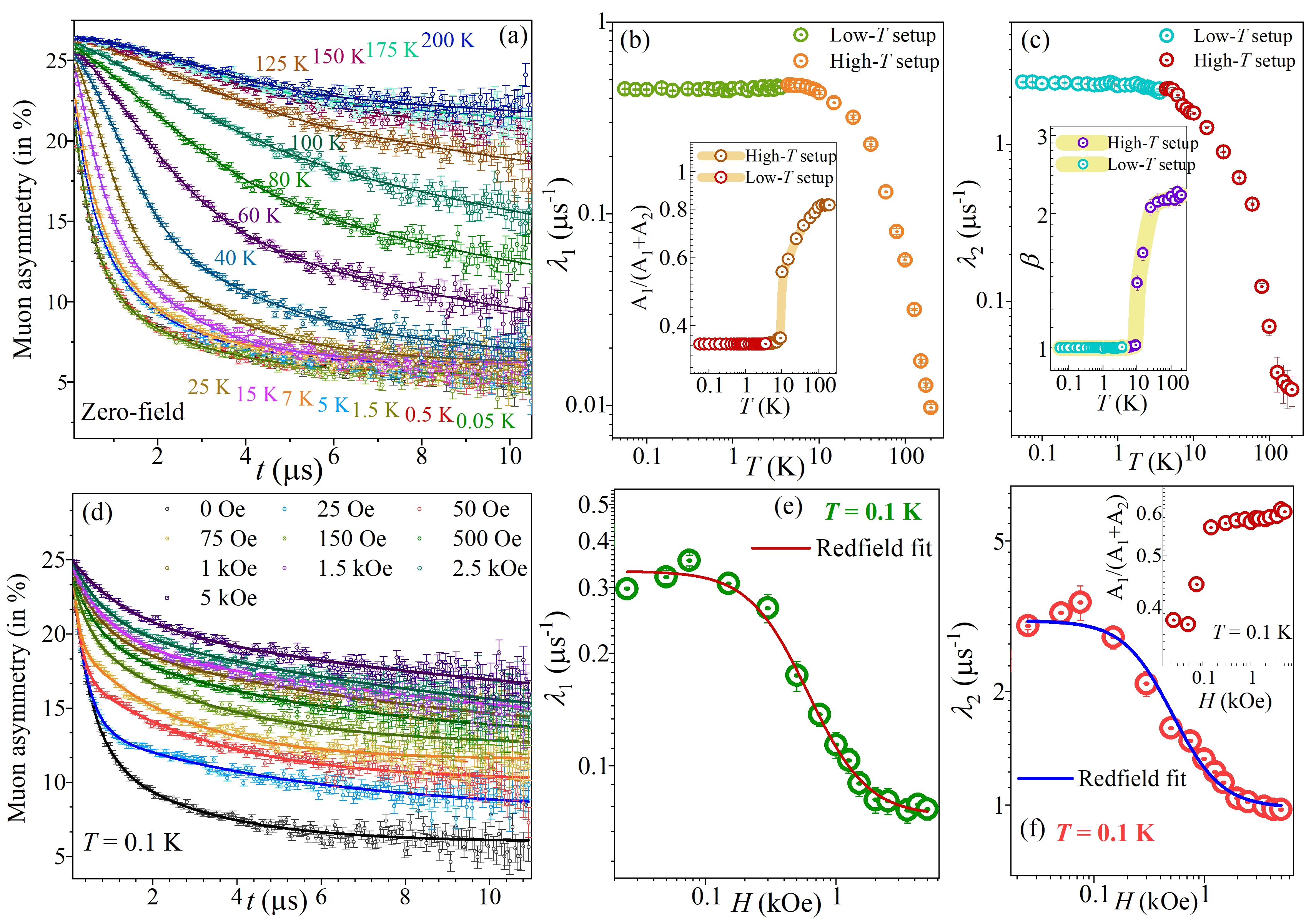}
\caption{
(a) Zero-field (ZF) $\mu$SR asymmetry spectra collected at selected temperatures. (b) Temperature dependence of the slow relaxation rate $\lambda_1$ obtained from fitting the ZF-$\mu$SR data; Inset: $T$-variation of the relative weight fraction of relaxing muon asymmetry amplitudes, $A_1/(A_1+A_2)$. (c) Temperature dependence of the fast relaxation rate $\lambda_2$. The inset displays the stretching exponent $\beta$ as a function of temperature. (d) Longitudinal-field (LF) $\mu$SR asymmetry spectra measured at $T=0.1$ K under various applied magnetic fields. (e) Field dependence of $\lambda_1$ at $T=0.1$ K. The solid line represents the fit using the Redfield model. (f) Field dependence of $\lambda_2$ at $T=0.1$ K together with the corresponding Redfield fit. The inset shows the LF-dependence of the relative weight fraction of relaxing muon-asymmetry, $A_1/(A_1+A_2)$.}
\label{FIG:musr1}
\end{figure}
To confirm the magnetic ground state and the true nature of local spin dynamics in \PSMIO, we employed muon-spin-relaxation ($\mu$SR), a technique perfectly suited for detecting weak magnetic order and/or partial spin-freezing of local moments, down to 50 mK. The zero-field (ZF)-$\mu$SR asymmetry spectra [Fig. \ref{FIG:musr1}(a)] show no oscillations or 1/3rd muon-polarization-recovery down to 50 mK, evidencing absence of static magnetic order in PSMIO as consistent with our other experiments. All the ZF-muon asymmetry curves were reliably fit using a combination of two-component muon relaxation (slow \& fast) plus a flat background as, $A(t) = A_{\mathrm{bkg}} + A_{1}\exp(-\lambda_{1} t) + A_{2}\exp(-(\lambda_{2} t)^{\beta}$) [see details in the SM], and the extracted parameters from the ZF-$\mu$SR data fittings are summarized in Fig. \ref{FIG:musr1} (b)-(c) and Fig.S6 of SM. We ascribe the slow relaxing part (second term) to the Ir-moment-fluctuations, while the fast relaxation (third term) to the Pr-spin-fluctuations due to larger Pr$^{3+}$ magnetic moments. Between 200 and 10 K, both the slow \& fast relaxation rates, $\lambda_1$ and $\lambda_2$, respectively, exhibit rapid increase with decreasing temperature, referring to slowing down of Ir- and Pr-moments-fluctuations through the development of magnetic correlations. Despite such an obvious slowing down of the spin-dynamics, no sign of magnetic ordering is observed till down to 50 mK. Rather interestingly, below 5 K, both the relaxation rates level off at $\lambda_1$ $\sim$ 0.45 $\mu s^{-1}$ and $\lambda_2 \sim$ 2.45 $\mu s^{-1}$, and maintain a temperature-independent flat plateau-like behavior in the $T$-window of 0.05-5 K. This endorses persistent strong quantum spin-fluctuations of the individual Ir- and Pr-sublattices, a hallmark signature of QSL ground state \cite{Own_prb_2024,Nag_prl_2016,Own_prm_2024,Kundu_prl2020,Bachhar_prbL2025,Khuntia_prb2026}. The stretched exponent, $\beta$, of the fast relaxation, through a continuous decrease upon $T$-lowering, approaches $\beta \sim 1$ below $10\,\mathrm{K}$, and finally, nearly saturate at $\beta \sim 0.995-1$ between $0.05$ and $5\,\mathrm{K}$. This reflects homogeneous fluctuating local internal fields in the low-$T$ ($<5\,\mathrm{K}$) magnetic phase of this material. 
Again, this $\beta$-value of $\sim 1$ ($>> 1/3$ of the canonical spin-glass/cluster-glass) in the $T$-range of $0.05$ -- $5\,\mathrm{K}$ further rules out any spin-freezing in the ground state. Moreover, the relative weight-fraction ($\frac{A_1(A_2)}{A_1+A_2}$) of the relaxing muon-asymmetry amplitudes steeply decreases (increases) with decreasing temperature until about 10 K and then, it attains a nearly saturation with value $\sim 0.4~(0.6)$ between 5 K and 50 mK. These results point to the cross over from a thermally disordered paramagnetic phase ($>200$~K) to a quantum disordered homogeneous spin-liquid-like phase below $\sim5$ K via an inhomogeneous short-range magnetically correlated phase at intermediate temperature region $10~K <~T~<200~K$.
\par
\begin{figure}
\centering
\includegraphics[width=0.5\textwidth]{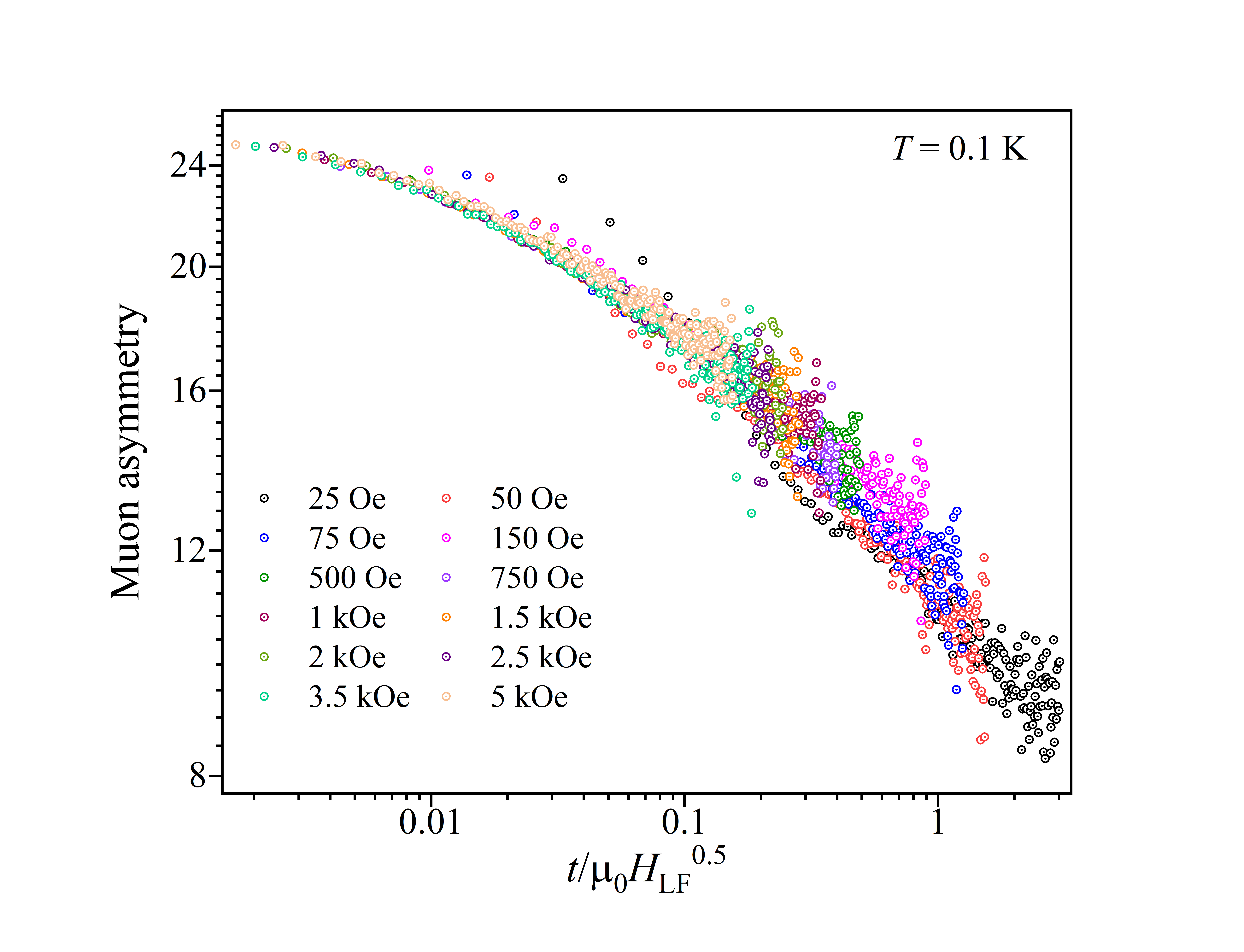}
\caption{Time-field scaling of the longitudinal-field (LF) $\mu$SR asymmetry spectra collected at $T=0.1$ K under applied magnetic fields ranging from 25 Oe to 5 kOe. The asymmetry is plotted as a function of the scaled variable $t/\mu_0H^{\alpha}$ with $\alpha = 0.5$. The collapse of the spectra onto a universal curve demonstrates the validity of the time-field scaling relation and indicates cooperative spin dynamics with a broad distribution of fluctuation timescales.}
\label{FIG:musr2}
\end{figure}
We have also performed the muon decoupling experiments, {\it i.e.}, the $\mu$SR measurements in applied several longitudinal-fields (LFs) at 0.1 K, and the results are illustrated in Fig. \ref{FIG:musr1} (d)-(f) [see detail explanation and discussion in SM]. Despite the gradual suppression of muon-depolarization from the effect of internal local fields with increasing LF, interestingly however, complete muon-decoupling is still missing even at the highest LF and significant muon-spin-relaxation (corresponding to either of the Ir \& Pr-moments-fluctuations) is evident at the maximum applied 5 kOe LF. This manifests the persistence of strongly fluctuating local moments down to at least 50 mK and validates a truly dynamic QSL ground state in \PSMIO. The Redfield formula fittings to the LF-dependent relaxation rates (see in Fig. \ref{FIG:musr1} (e), (f), and the discussion in SM) provide an estimation of magnitude and frequency of the fluctuating local internal fields to be $H_{loc}\sim$ 36 Oe and $\nu\sim$ 34 MHz from the Ir-sublattice while $H_{loc}\sim$ 100 Oe and $\nu\sim$ 31 MHz from the Pr-sublattice, which are consistent with reported many QSL systems \cite{Own_prb_2024,Khuntia_prb2026,Li_prl2016,Mendels_prl2007,Lee_npjq2021}. Moreover, it is interesting to note that a reasonably good scaling of the 0.1 K LF-$\mu$SR asymmetry spectra in various applied LFs [see Fig. \ref{FIG:musr2}] is achieved over about 4 orders of magnitude of $\frac{t}{\mu_0H_{LF}^{\gamma}}$ with $\gamma~=$ 0.5. This type of universal scaling behavior is also a characteristic signature for QSL candidates. Additionally, 1 and 10 K muon decoupling experiments were conducted in applied several LFs, the results of which are displayed in Fig.S6 of SM and compared with those of the 0.1 K LF-$\mu$SR in Fig.S7 of the SM. Clearly, below 5 K, only negligible $T$-dependence of the muon-spin relaxation rates as a function of LF supports further rapid spin fluctuations and absence of spin-ordering/freezing in the ground state of \PSMIO \cite{Own_prb2025,Kundu_prl2_2020}. 
Finally, we tested the credibility of universal scaling behavior among the distinct thermodynamic entities, as shown in the SM. Together with the scale-invariant time-field scaling of the 0.1 K LF-$\mu$SR asymmetry data, the lack of universal scaling and data collapse of $\chi(T)$, $M(H)$, and $C_m/T$, rejects a random-singlet-state, unlike the reported frustrated quantum magnets \cite{Khatua_communphys_2022,Lee_prb2_2023,Lee_prr2024}, and reinforces an intrinsically correlated dynamic QSL ground state in \PSMIO.
\par
In fact, the nearly equilateral Ir-triangular network [see Fig.S1(c) in the SM] brings high degree of geometric exchange frustration that promotes enhanced quantum fluctuations among the iridium local moments, and hence, favors stabilizing a fluctuation-dominated correlated dynamic magnetic ground state in this system. On the other hand, Sr-doping depletes the Pr$^{3+}$-magnetic network and therefore, weakens the magnetic interactions between the Pr-local moments. This leads to the stronger muon-spin relaxation (fast relaxing component) in the Pr-sublattice by means of slowly fluctuating Pr-local moments. Moreover, the fluctuating internal field of the Ir-sublattice could promote the weakly correlated Pr$^{3+}$-moments to continually fluctuate through an exchange-induced effect.
\par
{\it Conclusion:} To summarize, through a complementary set of experiments we have probed the magnetic ground state and the spin dynamics of a homogeneous, chemically ordered, stoichiometric, pure single-phase sample of a rare-earth iridate DP \PSMIO~with desired cation-valences. We propose the ground state of PSMIO to be a gapless quantum spin-liquid. Despite large AFM exchange interactions ($\Theta_W\sim-45$ K) between the local moments, the PSMIO material negates any kind of static magnetic ordering (neither a long-range magnetic ordering nor a frozen ground state) down to 0.05 K at least, as inferred from our combined bulk and local probe magnetic as well as thermodynamic characterizations. On top of it, the detailed ZF and LF-$\mu$SR investigations confirm the persistence of strong quantum spin-fluctuations and a truly dynamic nature of the local moments till down to 0.05 K. Taken together, the absence of data collapse and universal scaling behavior strongly recommend an intrinsic QSL ground state. Further, the low-$T$ specific heat provides evidence of gapless low-lying fermionic-like spin excitations in the QSL ground state of this hybrid 4$f$/5$d$ double perovskite system. Our present work offers a strong impetus for the experimental realization of spin-liquids in three-dimensional iridate double perovskite family of frustrated quantum magnets. Our results will motivate future theoretical exchange calculation study in order to gain deeper insights into the origin of magnetic frustration and the resulting unconventional spin-fluctuating magnetic ground state of this material. In addition, inelastic neutron scattering measurements will validate our conclusion of the presence of non-trivial low-energy excitations in the spin-liquid phase of \PSMIO. 
\par
{\it Acknowledgments:} A.B. and D.T.A. thank the EPSRC UK for the funding (Grant No. EP/W00562X/1). D.D. thanks DST-INSPIRE for supporting fellowship. A.B. further acknowledges Lalit Narayan Mithila University for giving financial support. S.R. acknowledges the Anusandhan National Research Foundation (ANRF), India (Project no. CRG/2023/001060), and the UGC-DAE CSR scheme (CRS/2023-24/1646) for funding. A.B. and D.T.A. would like to thank the Royal Society of London for International Exchange funding between the UK and Japan, and Newton Advanced Fellowship funding between the UK and China. The authors acknowledge the TRC-DST of IACS, and the Materials Characterization Lab (MCL) of ISIS facility, UK, for support to conduct several experiments. 

\bibliography{sorsamp}

\end{document}